\documentclass[11pt,a4paper]{article}
\usepackage{preprint}
\def\bfe{{\bf e}}
\def\col{\mbox{col}}
\def\rank{\mbox{rank}\;}
\def\caly{{\cal Y}}
\def\calg{{\cal G}}
\def\cali{{\cal I}}
\def\calh{{\cal H}}
\def\calc{{\cal C}}
\def\calb{{\cal B}}
\def\call{{\cal L}}
\def\calf{{\cal F}}
\def\cala{{\cal A}}
\def\rea{\mathbb{R}}
\def\adj{\mbox{adj}}
\def\diag{\mbox{diag}}

\def\begmat#1{\begin{bmatrix}#1\end{bmatrix}}
\def\begali#1{\begin{align}{#1}\end{align}}
\def\begalis#1{\begin{align*}{#1}\end{align*}}
\def\begequ{\begin{equation}}
\def\endequ{\end{equation}}
\def\lab{\label}
\def\begenu{\begin{enumerate}}
\def\endenu{\end{enumerate}}
\def\begrem{\begin{remark}\rm}
\def\endrem{\end{remark}}
\def\beglem{\begin{lemma}}
\def\endlem{\end{lemma}}
\def\TAC{{\it IEEE Trans. Automatic Control}}
\def\AUT{{\it Automatica}}
\def\intnum{\mathbb{Z}}
\def\IJRNLC{{\it Int. J. on Robust and Nonlinear Control}}
\def\IJC{{\it Int. J. of Control}}
\def\AJC{{\it Asian J. of Control}}
\def\CST{{\it IEEE Trans. Control Systems Technology}}
\def\ARC{{\it IFAC Annual Reviews in Control}}
\def\begsubequ{\begin{subequations}}
\def\endsubequ{\end{subequations}}
\def\begpro{\begin{proposition}}
\def\endpro{\end{proposition}}
\def\begass{\begin{assumption}}
\def\endass{\end{assumption}}
\def\begproo{\begin{proof}}
\def\endproo{\end{proof}}

\graphicspath{{./}{figures/}}
\hypersetup{pdftitle={Two New Algebraic Observers for Non-uniformly Observable State-Affine Systems},
 pdfauthor={Bowen Yi, Romeo Ortega, Olga Zarina, Alexey Bobtsov, Anton Pyrkin}}
\runningheads{Algebraic Observers for State-Affine Systems}{B. Yi et al.}
\title{Two New Algebraic Observers for\\Non-uniformly Observable State-Affine Systems}
\author{Bowen Yi$^{1}$\quad Romeo Ortega$^{2}$\quad Olga Zarina$^{3}$\quad
 Alexey Bobtsov$^{3,4}$\quad Anton Pyrkin$^{3,4}$}
\affiliations{$^{1}$Department of Electrical Engineering, Polytechnique Montr\'eal \& GERAD, Montr\'eal, QC H3T 1J4, Canada\\
 $^{2}$Departamento Acad\'emico de Ingenier\'ia El\'ectrica y Electr\'onica, ITAM, Progreso Tizap\'an,\\
 R\'io Hondo 1, Ciudad de M\'exico, 01080, M\'exico\\
 $^{3}$Department of Control Systems and Robotics, ITMO University, Kronverkskiy av. 49, Saint Petersburg, 197178, Russia\\
 $^{4}$HDU-ITMO Joint Institute, Hangzhou Dianzi University, Hangzhou, 310005, China\\[4pt]
 Corresponding author: \href{mailto:bowen.yi@polymtl.ca}{bowen.yi@polymtl.ca}}
\begin{document}
\maketitle
\begin{abstract}
In this paper we propose two new state observers  for nonlinear systems which are affine in the state. The first design proceeds in three steps, first we construct the regressor equation used in standard generalized parameter estimation-based observer. Second, the regressor is extended following the well-known Kreisselmeier's procedure and, thirdly, the extended regressor is inverted to compute the state estimate directly. It is shown that the extended regressor matrix is strictly positive definite under the weak assumption of {\em interval excitation} of the  regressor. The second observer proceeds from the solution of a Riccati equation and an associated dynamic equation needed to construct the desired error model, which is an algebraic equation relating the unknown state with the Riccati matrix. It is then shown that, if the system is simply {\em observable}, the Riccati matrix is {\em uniformly positive definite} hence---like in the first observer---the state can be recovered algebraically.  The three main features of the observers are: (i) Global convergence is ensured in {\em ``Almost Instantaneous'' time}; (ii) Applicability to {\em non-uniformly-completely-observable} systems; (iii) Straightforward {\em extension} to the cases of unknown time-varying (or switching) parameters and presence of measurement delay. Moreover, one of the observers has a very {\em simple structure} and its tuning procedure is trivial, while the second observer requires the solution of a Riccati equation. Simulation studies with academic and physical systems show that the achieved performance is far superior to the one attained with classical observer design methods, such as the Kalman-Bucy filter and Luenberger observer. The two physical systems presented here are {\em not in state-affine form} but they can be immersed into one---demonstrating the wide applicability of the proposed observers.
\end{abstract}

\section{Introduction and Problem Formulation}
\lab{sec1}
In this paper we continue our study of state observer design for {\it state-affine} systems, whose dynamics are described by \cite[Equation 3.1]{BERbook}:
\begali{
\nonumber
\dot x &=\cala(y,u)x+\calb(y,u)  {u}\\
\lab{staaff}
y & = h(x,u),
}
where $x(t) \in \rea^n$ is the {\it unmeasurable} state, $y(t)  \in \rea^p$ denotes the measured output signal and $u(t) \in \rea^m$ is the control input. Evaluating  the matrices $\cala$ and $\calb$  and the function $h(x,u)$ of the system above along the input and output trajectories we can rewrite the system \eqref{staaff} in the form
\begsubequ
\lab{sys}
\begali{
\lab{sysdotx}
\dot x &=A(t)x+B(t)u\\
\lab{sysy}
y &=h( {x,u}),
}
\endsubequ
with $A(t) \in \rea^{n \times n},B(t) \in \rea^{n \times m}$  defined via
$$ A(t):=\cala(y(t),u(t)),\;B(t):=\calb(y(t),u(t)).
$$
When the read-out map is linear in $x$, that is,
\begequ
\lab{linmap}
h(x,u)=\calc(u) x,
\endequ
the resulting model can be clearly viewed as a linear time varying (LTV) system. The most popular observer used for LTV systems is the Kalman--Bucy Filter (KBF) introduced in \cite{KALBUC}. {It is well known that standard global convergence results
for this observer often require a strong excitation condition, namely, {\em uniform complete observability} (UCO) of the pair
$(C(t),A(t))$, together with appropriate controllability and boundedness conditions \cite{BERbook,KALBUC,BESbook}.}

In a recent paper \cite[Proposition 2]{WANORTBOB} it was shown that state observation of LTV systems is possible imposing only the assumption of {\it observability}. For, it is proposed to use the recently reported {\it generalized parameter estimation-based observers} (GPEBO) \cite{ORTetal_aut21_gpebo}. The main feature of GPEBO is that the problem of state observation is recast as a problem of {\it parameter} estimation, namely of the systems initial conditions. This approach has proven to be very successful for the state observation of state-affine systems  {and systems evolving on matrix Lie groups}, and many extensions and practical applications to the method have been reported \cite{BEZetal,BOBetalaut21, BOBetalijc,YIMAN,YIJINMAN}. However, as the construction of GPEBO relies on {\em recursive parameter estimation}, the dynamics of the identifier induce  {an additional transient in} the state reconstruction. To improve the transient performance of the observer we proposed in \cite{ORTetal_aut26} to replace the recursive parameter estimator by an algebraic estimator that computes the parameters in a single {\em algebraic operation}---namely, a matrix inversion. Another key feature of these algebraic observers is that, in contrast with standard asymptotically convergent observers,  {their} transient behavior is {\em not dependent} on the prior knowledge of the systems initial state. Indeed, in classical observers the {\em initial value} of the state estimation error $\tilde x(t):=\hat x(t)-x(t)$ is clearly $\hat x(0)-x(0)$, where $\hat x(t)$ is the state of a dynamic system-based observer,  whose initial conditions are chosen by the designer. In algebraic observers, as the construction of the estimate is algebraic---and not via the implementation of an auxiliary dynamical system---such a direct dependence is conspicuous by its absence.

To construct the algebraic relation, from which we can compute the unknown parameters, we propose in \cite{ORTetal_aut26} to do a dynamic extension of the GPEBO {linear regression  {equation}} (LRE) using {linear time-invariant} (LTI) filters \cite{ORTNIKGER,ORTetal_tac21}. The resulting extended regressor is now a square matrix upon whose inversion we can compute {\em in one shot} the unknown parameters. It is shown in  \cite{ORTetal_aut26} that a significant performance improvement is achieved with this modification. Moreover, it is shown that the {\em interval excitation} (IE) of the original vector regressor is a sufficient condition to ensure that the extended regression matrix is invertible {\em almost everywhere}. Although this property is sufficient to obtain a workable design---introducing {\em ad-hoc} numerical singularity avoiding fixes---it is desirable to propose a design that avoids  {these} additional difficulties. Proposing two designs that satisfy this requirement is the main contribution of this paper.

In the first observer design we replace the LTI filtering used in \cite{ORTetal_aut26} to create the dynamic extension by the LTV operator associated to the procedure proposed by Kreisselmeier in his foundational paper \cite{KRE}---for this reason we give to the proposed observer the name Kreisselmeier Algebraic Observer (KAO). In \cite{ARAetal_tac23} it is shown that if the original regressor is IE then the {\em determinant} of the extended regressor is also IE. In this paper we strengthen this result by showing that the extended regressor is actually {\em strictly positive definite}.

The second design does not rely on the preliminary construction of a GPEBO, but involves directly the solution of a slightly more complicated Riccati equation, from which we derive the matrix equation that we use to compute the unknown parameters.  To simplify the notation, we give to this observer the name Riccati Algebraic Observer (RAO). There are two interesting features of this observer that distinguish it from the KAO. First, we prove that in this case IE of the regressor ensures that the matrix to be inverted is {\em uniformly positive definite}---assuring for this observer very strong robustness properties. The second distinguishing feature is that, since the design of the RAO does not rely on a preliminary GPEBO design, we remove the assumption of stability of the {homogeneous} system $\dot x = A(t)x$---always imposed in GPEBO.

The remainder of the paper is organized as follows. To simplify the presentation of the results we first consider the case of {\em linear read-out map} \eqref{linmap} dealing, effectively, with {an LTV} system. The procedure to deal with a nonlinear, but polynomial, map is discussed in Section \ref{sec4}.  In Section \ref{sec2}, after giving two preliminary lemmata, we present the design of the KAO for the case of linear read-out map.  In Section \ref{sec3} we present the main result for the {RAO}. As indicated above, the case of nonlinear---but {\em separable}---read-out map is discussed in Section \ref{sec4}. Section \ref{sec5} presents some simulation results.  The paper is wrapped-up with concluding remarks and future research in  Section \ref{sec6}. A key result regarding IE is recalled in Appendix \ref{appa}.\\

\noindent {\bf Notation.} ${\bf I}_n$ is the $n \times n$ identity matrix, ${\bf 0}_{n \times s}$ is an $n \times s$ matrix of zeros and $\bfe_j \in \rea^n$ is the $j$-th component of the Euclidean basis. $\rea_+$ and $\intnum_+$ denote the positive real and integer numbers, respectively. For $q \in \intnum_+$ we define the set $\bar q:=\{1,2,\dots,q\}$. For a vector $a \in \rea^n$, we denote its Euclidean norm by $|a|$ and for a matrix $A \in \rea^{n \times m}$ its Euclidean matrix norm is denoted $\|A\|$. The {\em reciprocal condition number} of a matrix $A$ is denoted ${\tt rcond}(A)$. The action of an LTI filter $\calf(p) \in \rea(p)$ at {a smooth signal} $w(t)$ is denoted as $\calf(p)[w]$, where $p^k[w]:=\frac{d^k w(t)}{dt^k}$. To simplify the notation,  when clear from the context, the time argument in the signals is omitted. {For a symmetric positive semidefinite matrix
$P=U\mathrm{diag}(\lambda_1,\ldots,\lambda_n)U^\top$,
with $U$ orthogonal, $P^\dagger$ denotes its
Moore--Penrose pseudoinverse, defined as
$
    P^\dagger := U\mathrm{diag}
    (\lambda_1^\dagger,\ldots,\lambda_n^\dagger)U^\top,
$
where $\lambda_i^\dagger=\lambda_i^{-1}$ if $\lambda_i>0$,
and $\lambda_i^\dagger=0$ otherwise.
}
\section{Design of the Kreisselmeier Algebraic Observer}
\lab{sec2}
In this section we present the {KAO} for LTV systems, whose design relies on the application of two lemmata, which are given first.  The first lemma pertains to the construction of a representation of the state of the system as a linear function of an unknown parameter vector and the derivation of {an LRE} for the latter---this is the first step in the design of the well known GPEBO as reported in \cite{ORTetal_aut21_gpebo}. The second lemma concerns the application of the Kreisselmeier dynamic regression extension (KDRE) reported in \cite{KRE} and thoroughly analyzed in \cite{ARAetal_tac23}.
\subsection{Preliminary lemmata}
\lab{subsec2.1}
\beglem
\lab{lem1}
Consider the LTV system \eqref{sys} with $A(t) \in \rea^{n \times n},B(t) \in \rea^{n \times m}$ and $C(t) \in \rea^{p \times n}$ {\em known} and {bounded} and the unforced system $\dot x =A(t)x$ {\em stable}. Define the dynamic extension
\begsubequ
\lab{xiphi}
\begali{
\lab{xi}
	\dot \xi & = A(t) \xi + B(t)u,\;\xi(0)=\xi_0 \in \rea^n\\
	\lab{dotphi}
	\dot \Phi &= A(t) \Phi,\;\Phi(0)=I_n
}
\endsubequ
\begenu
\item[{\bf F1}] The state of the system satisfies the equation
	\begequ
	\lab{x}
	x  = \xi - \Phi \theta,
	\endequ
with $\theta \in \rea^n$ a vector of {\em unknown parameters}.
\item[{\bf F2}] The following LRE holds true
\begequ
\lab{lre}
Y={\varphi^\top} \theta,
\endequ
where
$$
Y := { C(t) \xi -y },\;{\varphi^\top} := C(t) \Phi.
$$
\endenu
\endlem

The proof of Lemma \ref{lem1} may be found in \cite[Proposition 1]{ORTetal_aut21_gpebo}.

To streamline the presentation of the second lemma we need the following.

\begin{definition}\em \cite{KRERIE,TAObook}
For given $t_0 \geq 0$ and $t_c > 0$, the matrix $\varphi(t) \in \rea^{n \times p}$ is said to be  {$(t_0,t_c)$-IE} if there exists a constant $C_c > 0$ such that
$$
\int_{t_0}^{t_0+t_c} \varphi(s)\varphi^\top(s)\,ds
\geq C_c I_n.
$$
\end{definition}

\beglem
\lab{lem2}
Consider the LRE \eqref{lre}. Define the dynamic extension
\begsubequ
\lab{dynext}
\begali{
\lab{dotpsi}
\dot \Psi & = -a\Psi + {\varphi \varphi^\top}, \; \Psi(0)={\bf 0}_{n \times n}\\
\lab{dotcaly}
\dot \caly &= -a \caly + {\varphi Y}, \; \caly(0)={\bf 0}_{n \times 1},
}
\endsubequ
{with a free parameter $a>0$.}
\begenu
\item[{\bf R1}] The following {\em dynamically extended} LRE holds true
	\begequ
	\lab{dynextlre}
	\caly = \Psi \theta.
	\endequ
\item[{\bf R2}] The following implication is true
\begequ
\lab{keyimp}
\varphi \in  {(t_0, t_c)-}\mbox{IE}\;\implies\; \Psi(t) > {\bf 0}_{n \times n},\;\;\forall t \geq t_0+t_c.
\endequ
\endenu
\endlem

\begproo
The proof of claim {\bf R1} may be found in \cite[Proposition 1]{ARAetal_tac23}. We now proceed to prove the claim  {\bf R2} of strict positivity. To simplify the notation, define $T:=t_0+t_c$. From \eqref{dotpsi} we have that
\begalis{
\Psi(T)&=\int_0^T{e^{-a(T-s)}\varphi(s)\varphi^\top(s)}ds\\
& \geq e^{-at_c}\int_{t_0}^T\varphi(s)\varphi^\top(s)ds\\
& \geq C_ce^{-at_c}{\bf I}_n >0.
}
On the other hand, for all $t \geq T$, we have
\begalis{
\Psi(t)&=e^{-a(t-T)}\Psi(T)+\int_{T}^te^{-a(t-s)} \varphi(s) \varphi^\top(s) ds\\
& \geq e^{-a(t-T)} \Psi(T)>0,
}
completing the proof.
\endproo

\begrem
\lab{rem2}
{Notice that, for $\varphi^\top(t)=C(t)\Phi(t)$, the IE condition is equivalent to observability on the interval $[t_0,t_0+t_c]$ of the LTV {pair $(C(t), A(t))$} \cite{RUGbook}.}
\endrem

\begrem
\lab{rem3}
As explained in \cite{ORTNIKGER} extended regressors can be obtained applying an {\em arbitrary linear operator} $\calh: \call_\infty^p \to \call_\infty^n$ to the original LRE \eqref{lre} yielding
$
\calh\{Y\}=\calh\{\varphi^\top\}\theta.
$
In \cite[Proposition 4]{ORTetal_tac21} a state-space realization of the operator $\calh$ corresponding to KRE is identified.
\endrem
\subsection{Main Result}
\lab{subsec2.2}
In this subsection we present the construction of the KAO for {LTV} systems proceeding from the design of a GPEBO and adding the KDRE---explained in Lemmata \ref{lem1} and \ref{lem2}, respectively.

\begpro
\lab{pro1}
Consider the LTV system \eqref{sys} with $A(t) \in \rea^{n \times n},B(t) \in \rea^{n \times m}$ and $C(t) \in \rea^{p \times n}$ {\em known} {and bounded,} and the unforced system $\dot z =A(t)z$ {\em stable}. Consider the construction of the dynamically extended LRE described in {Lemmata} \ref{lem1} and \ref{lem2}. Assume {$(C(t),A(t))$ is observable on $[t_0, t_0+ t_c]$.} Then, the following identity holds
\begequ
\lab{xobs}
x(t)=\xi(t)-\Phi(t) \Psi^{-1}(t)\caly(t),\;\forall t \in [t_0+t_c,\infty).
\endequ
\endpro

\begin{proof}
From \eqref{x} and \eqref{dynextlre} it is clear that if the square matrix $\Psi$ is full rank \eqref{xobs} holds true.
Now, under the assumption that $\varphi$ is IE, we have from {\bf R2} of Lemma \ref{lem2} that the {matrix $\Psi$ is positive definite for all $t \geq t_0 + t_c$}. Hence, the dynamically extended LRE \eqref{dynextlre}
yields
\[
\theta=\Psi^{-1}(t)\caly(t),\quad
\forall t\geq t_0+t_c.
\]
Substituting this identity into \eqref{x} completes
the proof.
\end{proof}

\begrem
\lab{rem4}
Following the construction proposed in the {\em dynamic regressor extension and mixing} (DREM) parameter estimator \cite{ARAetal_tac17} we can multiply the dynamically extended regressor equation \eqref{dynextlre} by the adjugate of the matrix $\Psi$ to obtain the {\em scalar} regressions
$$
(\adj\{\Psi\}\caly)_i=\Delta \theta_i,\;i \in \bar n,
$$
with $\Delta:=\det\{\Psi\}$. Under the assumption that $\varphi(t)$ is IE, the design of this DREM-based algebraic observer is terminated with the identity
$$
x(t)=\xi(t)-\Phi(t)\frac{1}{\Delta(t)}\adj\{\Psi(t)\}\caly(t).
$$
An argument in favor of the DREM-based observer with respect to the KAO is the less demanding numerical computation of the determinant and the adjugate with respect to the inversion of the matrix $\Psi$---see \cite[Remark 1]{ARAetal_tac23} for a comment in this respect.
\endrem

\begrem
It should be underscored that, under the IE condition, the matrix $\Psi(t)$ is strictly positive definite for all $t\geq t_0+t_c$, but is not necessarily {\em uniformly} positive definite---this stronger property is ensured  {if $\varphi$} is persistently exciting. Consequently, although the inverse $\Psi^{-1}(t)$ exists for all $t\geq t_0+t_c$, it is not necessarily uniformly bounded.
\endrem
\section{Riccati Algebraic Observer}
\lab{sec3}
The key idea of the proposed design is to directly construct an LRE for the current state $x(t)$ of the form
$q(t)=P(t)x(t)$, thereby avoiding the explicit computation of the
fundamental matrix $\Phi$ required in the GPEBO framework.
To this end, we exploit a Riccati differential equation to generate
the regressor matrix $P(t)$, whose dynamics are designed to ensure
its boundedness and, under the IE condition, its uniform positive
definiteness after a finite time.

{The resulting observer enjoys the following additional merits compared to the KAO:}
\begin{itemize}
    \item[-] The proposed RAO is applicable to LTV systems whose
    unforced dynamics are \emph{unstable}.
    \item[-] Under the IE condition, the algebraic reconstruction
    of the state is \emph{uniformly} well defined after a finite time.
\end{itemize}

More precisely, we propose the following observer
\begin{equation}
\label{eq:obs}
\begin{aligned}
    \dot P & = - A(t)^\top P  - PA(t) - P^2 + C(t)^\top C(t) + k(t) P, & P(0)=\mathbf{0}_{n \times n}
    \\
    \dot q & = (-A(t)^\top - P + k(t) I)q + P  {B(t)u} + C(t)^\top y, & q(0)=\mathbf{0}
    \\
    \hat x(t) & = P^\dagger (t) q
\end{aligned}
\end{equation}
with $k(t) \ge 0$ bounded.

\begin{proposition}
\label{prop:rao}
\rm
Consider the system {\eqref{sysdotx} with linear output $y=C(t)x$} and the equations \eqref{eq:obs}.  {Assume that {$A(t)$, $B(t)$, $C(t)$ and $u(t)$ are known and bounded,} the input $u$ is such that the system state $x(t)$ is uniformly bounded, and the pair $(C(t), A(t))$ is observable on $[t_0, t_0 +t_c]$.} Then the following statements hold.

\begin{enumerate}
    \item The state is exactly reconstructed after
    the interval of excitation, i.e.,
    \[
        \hat x(t)=P^\dagger(t)q(t)=x(t),
        \quad \forall t\geq T:=t_0+ t_c.
    \]

    \item The matrix $P(t)$ is positive definite for all
    $t\geq T$, and all the signals of the observer are bounded.

    \item In particular, with the choice
    $
        k(t)=k_0[
        1-\frac{\lambda_{\min}(P(t))}{\varepsilon}
        ]_+,
    $
    where $[\ell]_+=\max(0, \ell)$, $k_0>2\|A\|_\infty$ and $\varepsilon>0$,
    the matrix $P(t)$ is uniformly positive definite,
    i.e., there exists a constant $\rho>0$ such that
    \[
        P(t)\succeq \rho I,\quad \forall t\geq T.
    \]
    Consequently, $P^{-1}(t)$ is uniformly bounded
    for all $t\geq T$.
\end{enumerate}
\end{proposition}
\begin{proof}
i)
Define the auxiliary error $e:=Px-q$. From
\eqref{staaff} and \eqref{eq:obs}, we obtain
\[
\begin{aligned}
    \dot e
    &= \dot Px + P\dot x - \dot q\\
    &= (-A^\top P-PA-P^2+C^\top C+kP)x + P(Ax+Bu)
    - (-A^\top-P+kI)q-PBu-C^\top y\\
    &= (-A^\top-P+kI)(Px-q)+ C^\top(Cx-y)\\
    &= (-A^\top-P+kI)e,
\end{aligned}
\]
where the last equality follows from $y=Cx$. From the selected initial conditions $P(0)=0$ and $q=0$, we have $e(0)=0$ and thus conclude that
$
e(t) =0, \; \forall t\ge 0.
$
As a result,
\begin{equation}
    P(t)x(t)=q(t),\quad \forall t\geq 0.
    \label{eq:alg_relation}
\end{equation}
Consequently, $\hat x=P^\dagger Px$. Since
$P^\dagger P$ is an orthogonal projection matrix,
$|\hat x(t)|\leq |x(t)|$. Moreover, whenever
$P(t)\succ 0$, we have $\hat x(t)=x(t)$.

ii) We next establish the boundedness and positive
definiteness of $P$. First, by the Riccati equation
and the initial condition $P(0)=0$, it follows that
$P(t)\succeq 0$. Let $a:=\|A\|_\infty, \;c:=\|C\|_\infty$, and $ \bar k:=\|k\|_\infty$.
Let $p:=\lambda_{\max}(P)$ and $v$ be a corresponding
unit eigenvector. Then, almost everywhere,
\[
\begin{aligned}
    \dot p
    &= v^\top\dot P v\\
    &= -2pv^\top Av-p^2+|Cv|^2+kp\\
    &\leq (2a+\bar k)p-p^2+c^2,
\end{aligned}
\]
where we have used $p = v^\top P v$, $|v|=1$, and
$
    v^\top P^2 v   = v^\top PPv
     =p v^\top Pv
     = p^2.
$

By the comparison lemma, there exists a constant
$\bar p>0$ such that
$
    0\preceq P(t)\preceq\bar p I,
    \quad \forall t\geq 0.
$
Hence, $P^2\preceq\bar p P$, which, together with
$k(t)\geq 0$, implies
\begin{equation}
\label{ineq:dotP}
    \dot P\succeq
    -A^\top P-PA-\bar p P+C^\top C.
\end{equation}
Let $\Phi$ be the fundamental matrix satisfying
$\dot\Phi=A(t)\Phi$ and $\Phi(0)=I$. We have
$$
\begin{aligned}
    \frac{d}{dt}\left(e^{\bar p t}\Phi^\top P\Phi\right)
    &= e^{\bar p t}\Phi^\top
    \left(\bar p P+A^\top P+\dot P+PA\right)\Phi\\
    &\underset{\eqref{ineq:dotP}}{\succeq} e^{\bar p t}\Phi^\top C^\top C\Phi.
\end{aligned}
$$
Integrating both sides yields
\[
\begin{aligned}
    P(t)\succeq \Phi^{-\top}(t)
    \bigg[&\int_0^t e^{-\bar p(t-s)}
    \Phi^\top(s)C^\top(s)C(s)\Phi(s)\,ds
    \bigg]\Phi^{-1}(t).
\end{aligned}
\]
Invoking the IE assumption, we obtain
$
    P(T)\succeq
    {C_c} e^{-\bar p T}
    \Phi^{-\top}(T)\Phi^{-1}(T)\succ 0.
$
Moreover, the above integral inequality ensures
that $P(t)\succ 0$ for all $t\geq T$.
Therefore,
$$
\hat x(t)=x(t), \quad \forall t \ge T.
$$
From \eqref{eq:alg_relation} and the boundedness
of $P$ and $x$, we conclude that $q$ is bounded.
Thus, $P,q,\hat x\in\mathcal L_\infty$.

iii) Finally, consider the particular choice
    $$
        k(t)=k_0[
        1-\frac{\lambda_{\min}(P(t))}{\varepsilon}
        ]_+,
    $$
where $k_0>2a$ and $\varepsilon>0$.
Let $r:=\lambda_{\min}(P)$ and $w$ be a corresponding
unit eigenvector. Then, almost everywhere,
\[
\begin{aligned}
    \dot r
    &= w^\top\dot P w\\
    &= -2rw^\top Aw-r^2+|Cw|^2+kr\\
    &\geq -2ar-r^2+kr\\
    &\geq (k_0-2a)r
    -\left(1+\frac{k_0}{\varepsilon}\right)r^2,
\end{aligned}
\]
where the last inequality follows from
$[s]_+\geq s$ and $r\geq0$.

Consider the scalar comparison system
\[
    \dot z=(k_0-2a)z
    -\left(1+\frac{k_0}{\varepsilon}\right)z^2,
\]
with $z(T)=r(T)>0$. Since $k_0>2a$, this system
has a strictly positive equilibrium
$
z^\star=\varepsilon\frac{k_0-2a}{\varepsilon+k_0}.
$
By the comparison lemma,
$
    r(t)\geq z(t)\geq \min\{r(T),z^\star\},
    \; \forall t\geq T.
$
Therefore, defining
\[
    \rho:=\min\left\{
    \lambda_{\min}(P(T)),
    \varepsilon\frac{k_0-2a}{\varepsilon+k_0}
    \right\}>0,
\]
we obtain
\[
    \rho I\preceq P(t)\preceq\bar p I,
    \quad \forall t\geq T.
\]
Consequently,
$P^{-1}\in\mathcal L_\infty([T,\infty))$.
This completes the proof.
\end{proof}

\begin{remark}\label{rem:information}\rm
     {The proposed RAO is closely related to the \emph{information filter} \cite{KWOetal},
    that is, the information form of the Kalman--Bucy filter (KBF)
    \cite{KALBUC,Anderson1979}. Indeed, let $\Sigma\succ0$ be the error
    covariance matrix of the KBF, and define the information matrix
    $P:=\Sigma^{-1}$ and the information vector $q:=P\hat x$. For identity
    noise intensity matrices, direct differentiation yields the differential
    equations in \eqref{eq:obs} with $k(t)\equiv0$. The RAO differs in two
    aspects. First, $P$ and $q$ are initialized at zero, that is, without prior
    information, which is not possible in the standard KBF since it
    corresponds to an unbounded $\Sigma(0)$. This ensures the identity $q=Px$
    and, hence, exact reconstruction of the state once $P$ is invertible.
    Second, the additional terms $k(t)P$ and $k(t)q$ preserve this identity
    and, with the gain proposed in Proposition \ref{prop:rao}, ensure uniform
    positive definiteness of $P$ after a single interval of observability,
    without requiring UCO.}
\end{remark}

\begin{figure}[htbp]
\centering
\includegraphics[width=.96\linewidth]{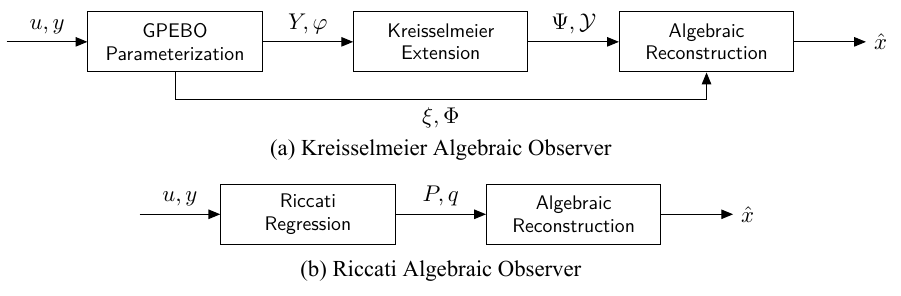}
\caption{Block diagrams of the proposed algebraic observers.}
\label{fig:observer_structure}
\end{figure}

{Fig. \ref{fig:observer_structure} shows the block diagrams of the proposed algebraic observers.}

\section{{Extension to} Nonlinear Output {Maps}}
\lab{sec4}
In the previous two sections we have assumed that the output $y$ is given by \eqref{linmap}. As shown in Lemma \ref{lem1} this assumption leads directly to the derivation of the LRE \eqref{lre}. Then, via KDRE, we obtain the dynamically extended LRE \eqref{dynextlre}, from which a simple matrix inversion and \eqref{x} yields the KAO \eqref{xobs}. On the other hand, for the RAO we also made the assumption of linear readout map. In this section we relax this linearity assumption and treat systems with nonlinear readout maps.

\subsection{KAO with nonlinear output}

The situation is more complicated if the output is given by $y=h(x,u)$, with $h$ {\em nonlinear} in $x$, and  the following assumption needs to be made to complete the design of the KAO.

\begass \em
\lab{ass1}
The read-out output map $h(x,u)$ is  {\em polynomial in} $x$,  {of degree $d \geq 1$, with coefficients that are known continuous functions of $u$.}
\endass

Equipped with the assumption above it is possible to prove the lemma below.

\beglem
\lab{lem3}
Consider the output $y=h(x,u)$, with $h:\rea^n \times \rea^m \to \rea^p$ verifying {\bf Assumption} \ref{ass1}, and the signals $\xi(t)\in\rea^n$ and $\Phi(t)\in\rea^{n\times n}$ generated via \eqref{xiphi} as indicated in Lemma \ref{lem1}. Define $q:=\binom{n+d}{d}-1 \geq n$. There exist {\em measurable} signals $M(t)\in\rea^p$ and $\varphi_{nl}(t)\in\rea^{q\times p}$, both independent of $\theta$, and a {\em mapping} $\calg:\rea^n\to\rea^q$ such that, for all $\theta\in\rea^n$,
\begequ
\lab{nlpre}
h(\xi(t)-\Phi(t)\theta,u(t))=M(t)+\varphi_{nl}^\top(t)\calg(\theta).
\endequ
{Moreover, the mapping $\calg$ is injective and admits the left inverse
$
\calg^{\tt L}(z):=
\begin{bmatrix}
{\bf I}_n & {\bf 0}_{n\times(q-n)}
\end{bmatrix}z,
$
which satisfies
$\calg^{\tt L}(\calg(\theta))=\theta$ for all $\theta\in\rea^n$.
}
\endlem
\begproo
To simplify the notation we give the proof for the case $\xi(t)\in\rea, \Phi(t)\in \rea^{1\times n}, \theta \in \rea^n, u(t)\in \rea$ and $h(x,u)=\sum_{k=0}^d a_k(u)x^k$---the extension to the general case follows {\em mutatis mutandis}.

Substituting $x(t) = \xi(t) - \Phi(t)\theta$ and applying the Binomial Theorem yields:
\begin{equation*}
 {h(x,u)} = \sum_{k=0}^d a_k(u(t)) \sum_{j=0}^k \binom{k}{j} \xi^{k-j}(t) (-1)^j \left(\Phi(t)\theta\right)^j
\end{equation*}

We now proceed to give the explicit construction of $M$, $\varphi_{nl}$, and $\calg(\theta)$. Towards this end, we separate the index $j = 0$ (independent of $\theta$) from the terms with $j \ge 1$. Evaluating the $j = 0$ term isolates the measurable component
\begin{equation*}
M(t) := \sum_{k=0}^d a_k(u(t)) \xi^k(t) \;\in \mathbb{R}.
\end{equation*}

For the remaining terms $j \ge 1$, we apply a Kronecker Power Expansion. Using the tensor product identity, where $\otimes$ denotes the Kronecker product, we separate $\Phi(t)$ and $\theta$ as
\begin{equation*}
\left(\Phi(t)\theta\right)^j = \Phi^{\otimes j}(t)\, \theta^{\otimes j}.
\end{equation*}

Let $\calg_j(\theta) \in \mathbb{R}^{m_j}$ denote the vector containing the $m_j = \binom{n+j-1}{j}$ unique monomials of degree $j$ in $\theta$, and let $\bar{\Phi}_j(t) \in \mathbb{R}^{m_j}$ be the vector obtained by adding the elements of $\Phi^{\otimes j}(t)$ that multiply the same monomial, so that $\Phi^{\otimes j}(t)\,\theta^{\otimes j}=\bar{\Phi}_j^\top(t)\calg_j(\theta)$.

Stacking the terms for $j=1,\dots,d$, we identify
$$
\begin{aligned}
    \calg(\theta) := \col(\calg_1(\theta),\dots,\calg_d(\theta))
\in \mathbb{R}^q,
\quad
\varphi_{nl}(t) := \col(\varphi_1(t),\dots,\varphi_d(t))
\in \mathbb{R}^q,
\end{aligned}
$$
with
$$
q = \sum_{j=1}^d m_j = \binom{n+d}{d} - 1,
\quad
\varphi_j(t) := (-1)^j \left( \sum_{k=j}^d \binom{k}{j} a_k(u(t)) \xi^{k-j}(t) \right) \bar{\Phi}_j(t).
$$
Since $\calg_1(\theta)=\theta$, the injectivity of $\calg$ and
the claimed expression for its left inverse follow immediately.
This completes the proof.
\endproo

The lemma below is used in the same spirit as Lemma 1 to generate a regression equation; however, in contrast to the LRE \eqref{lre}, the resulting equation is {\em nonlinearly parameterized}.

\beglem
\lab{lem4}
Consider the  {state-affine} system \eqref{sys}  {with nonlinear output}. Under {\bf Assumption} \ref{ass1} the following separable non-linearly-parameterized regression equation (NLPRE) holds true:
\begequ
\lab{nlpre1}
Y_{nl}(t)=\varphi^\top_{nl}(t)\calg(\theta),
\endequ
where the functions $Y_{nl}:=y-M$ and $\varphi_{nl}$ are {\em measurable}.
\endlem
\begproo
The proof is established replacing the expression of $x$, given in \eqref{x}, in the identity $y=h(x,u)$ and  rearranging terms.
\endproo

To apply the KDRE to the new NLPRE \eqref{nlpre1} we invoke {\em overparameterization} and define a vector
$$
\calg_{nl}:=\calg(\theta) \in \rea^q.
$$
Given this reparameterization it is clear that we can apply Lemma \ref{lem2} as follows.

\beglem
\lab{lem5}
Consider the LRE $Y_{nl}=\varphi_{nl}^\top\calg_{nl}$. Define the dynamic extension
\begalis{
	\dot \Psi_{nl} & = -a\Psi_{nl} + \varphi_{nl} \varphi_{nl}^\top, \; \Psi_{nl}(0)={\bf 0}_{q \times q}\\
	\dot \caly_{nl} &= -a \caly_{nl} + \varphi_{nl} Y_{nl},\;\caly_{nl}(0)={\bf 0}_{q \times 1}
}
 {with free parameter $a>0$.}
\begenu
\item[{\bf R1nl}] The following {\em dynamically extended} LRE holds true
	\begequ
	\lab{dynextlrenl}
	\caly_{nl} = \Psi_{nl} \calg_{nl}.
	\endequ
\item[{\bf R2nl}] The following implication is true
$$
\varphi_{nl}\in {(t_0,t_c)}\mbox{-IE}
\;\implies\;
\Psi_{nl}(t)\succ0,\quad\forall t\geq t_0+t_c.
$$
\endenu
\endlem

We are in position to present the main result of this subsection.

\begpro
\lab{prop:nl-kao}
Consider the  {state-affine} system \eqref{sys} with $A(t) \in \rea^{n \times n}$, $B(t) \in \rea^{n \times m}$ and  {$h(x,u)$} {\em known} and the unforced system $\dot z =A(t)z$ {\em stable}. Assume  {the function $h(x,u)$ satisfies}
{\bf Assumption} \ref{ass1}. Construct the NLPRE \eqref{nlpre1} and apply Lemma \ref{lem5} to generate the dynamically extended LRE \eqref{dynextlrenl}. Assume the  {signal} $\varphi_{nl}$ is  {$(t_0,t_c)$-IE}. Under these conditions, the following identity holds
$$
x(t)=\xi(t)-\Phi(t) \calg^{\tt L}\big(\Psi_{nl}^{-1}(t)\caly_{nl}(t)\big),\; {\forall t\geq t_0+t_c,}
$$
 {where $\calg^{\tt L}$ is defined in Lemma \ref{lem3}.}
\endpro
 {
\begproo
From {\bf R2nl} of Lemma \ref{lem5}, $\Psi_{nl}(t)$ is invertible for all $t\geq t_0+t_c$. Hence, \eqref{dynextlrenl} yields $\Psi_{nl}^{-1}(t)\caly_{nl}(t)=\calg_{nl}=\calg(\theta)$ and, by Lemma \ref{lem3}, $\calg^{\tt L}(\calg(\theta))=\theta$. The proof is completed by substituting $\theta$ into \eqref{x}.
\endproo
}

\begrem
\lab{rem5}
The problem of observer design of nonlinearly parameterized systems has recently been studied in the literature, we refer the reader to \cite{EFIetal} for a review of the recent publications and to \cite{YIFANORT} for a deep discussion on the issue of systems identifiability and its connection with observability.  \endrem

\begrem
\lab{rem6}
We make the observation that, if the map $h(x,u)$ contains {\em transcendental} functions of $x$,  {it may lead to \emph{non-separable} regressions}. That is, it is of the form
$$
Y_{nl}(t)=\varphi^\top_{nl}(t,\theta).
$$
Very few results for this case are available in the literature, see {\em e.g.}, \cite{EFIetal} for the design of an adaptive observer and \cite{ORTetal_aut24} for a parameter estimator. Although it is common to have in the dynamics of physical systems transcendental functions, they usually appear in the function $f(x,u)$. For this reason we consider {\bf Assumption \ref{ass1}} to be reasonable.
\endrem

\subsection{ {RAO with nonlinear output}}
\lab{subsec_nlrao}
We now extend the RAO of Section \ref{sec3}. In contrast to the KAO, we do not use the parameterization \eqref{x}. Instead, we lift the {\em state} and show that the vector of its monomials satisfies a state-affine system with {\em linear} output.

\beglem
\lab{lemlift}
Consider the system \eqref{sys} with $h$ verifying {\bf Assumption} \ref{ass1}. Let $\calg:\rea^n\to\rea^q$ be the mapping constructed in the proof of Lemma \ref{lem3}, that is, $\calg(x)$ is the vector containing all the monomials $x_1^{\alpha_1}\cdots x_n^{\alpha_n}$ with $1\leq\alpha_1+\cdots+\alpha_n\leq d$, ordered by increasing degree, so that its first $n$ elements are $x_1,\dots,x_n$. Define $x_{nl}(t):=\calg(x(t))$. There exist {\em measurable} $A_{nl}(t)\in\rea^{q\times q}$ and $C_{nl}(t)\in\rea^{p\times q}$, independent of $x$, such that
\begin{equation}
\lab{lifted}
\dot x_{nl}=A_{nl}(t)x_{nl}+B_{nl}(t)u,\qquad y_{nl}:=y-h(0,u)=C_{nl}(t)x_{nl},
\end{equation}
with $B_{nl}(t):=\begin{bmatrix}B(t)\\ {\bf 0}_{(q-n)\times m}\end{bmatrix}\in\rea^{q\times m}$.
\endlem

\begproo
By {\bf Assumption} \ref{ass1}, each element of $h(x,u)-h(0,u)$ is a linear combination of the monomials in $\calg(x)$, with coefficients depending on $u$. These coefficients define $C_{nl}(t)$.

To derive the state equation, consider a monomial $x^\alpha:=x_1^{\alpha_1}\cdots x_n^{\alpha_n}$ of degree $j=\alpha_1+\cdots+\alpha_n$, with $1\leq j\leq d$. From the chain rule and \eqref{sysdotx} we have
\begin{equation*}
\frac{d}{dt}x^\alpha=\sum_{i=1}^n\frac{\partial x^\alpha}{\partial x_i}\,\big(A(t)x\big)_i+\sum_{i=1}^n\frac{\partial x^\alpha}{\partial x_i}\,\big(B(t)u\big)_i.
\end{equation*}
Each partial derivative is either zero or a monomial of degree $j-1$, up to a constant factor. Since $A(t)x$ is linear in $x$ and $B(t)u$  {is computable from the measured signals $(u,y)$}, the first sum contains only monomials of degree $j$ and the second one only monomials of degree $j-1$. That is, differentiation does not generate monomials of degree larger than $d$. Therefore, $\dot x_{nl}$ is a linear combination of the elements of $x_{nl}$, with measurable coefficients that define $A_{nl}(t)$, plus the terms independent of $x$. The latter appear only for $j=1$, where $x^\alpha=x_i$ and the second sum equals $(B(t)u)_i$, which yields $B_{nl}(t)u$.
\endproo

\begpro
\lab{prop:nl-rao}
Consider the system \eqref{sys} with $A$, $B$, $u$ and $x$ bounded and $h$ verifying {\bf Assumption} \ref{ass1}. Define the observer
\begin{equation}
\lab{nlrao}
\begin{aligned}
\dot P_{nl}&=-A_{nl}^\top P_{nl}-P_{nl}A_{nl}-P_{nl}^2+C_{nl}^\top C_{nl}+k(t)P_{nl}, & P_{nl}(0)&={\bf 0}_{q\times q},\\
\dot\zeta_{nl}&=(-A_{nl}^\top-P_{nl}+k(t){\bf I}_q)\zeta_{nl}+P_{nl}B_{nl}u+C_{nl}^\top y_{nl}, & \zeta_{nl}(0)&={\bf 0}_{q\times 1},\\
\hat x&=\begin{bmatrix}{\bf I}_n & {\bf 0}_{n\times(q-n)}\end{bmatrix}P_{nl}^\dagger\zeta_{nl},
\end{aligned}
\end{equation}
with $k(t)=k_0\left[1-\lambda_{\min}(P_{nl}(t))/\varepsilon\right]_+$, $\varepsilon>0$ and $k_0>2\|A_{nl}\|_\infty$. If the pair $(C_{nl}(t),A_{nl}(t))$ is observable on $[t_0,t_0+t_c]$, then all signals are bounded, $P_{nl}(t)\succeq\rho {\bf I}_q$ for some $\rho>0$, and $\hat x(t)=x(t)$, for all $t\geq t_0+t_c$.
\endpro

\begproo
From Lemma \ref{lemlift}, $x_{nl}$ satisfies \eqref{lifted}, which is of the form \eqref{sys} with {\em linear} output. Since $A$, $B$, $u$ and $x$ are bounded and the coefficients of $h$ are continuous in $u$, the signals $A_{nl}$, $B_{nl}$, $C_{nl}$ and $x_{nl}$ are bounded. The claim follows applying Proposition \ref{prop:rao} to \eqref{lifted} and noting that the first $n$ elements of $x_{nl}$ are those of $x$.
\endproo

\section{Simulation Results}
\lab{sec5}
In this section we present some simulations that illustrate the  {applicability and} improved performance of the proposed algebraic observers. These include: a {\em ill-conditioned} LTI system, an LTV system with a {\em nonlinear read-out map}, a Permanent Magnet Synchronous Motor (PMSM) \cite{NAMbook} and a self-sensing magnetic bearing \cite{MASbook}.

\subsection{An ill-conditioned third-order LTI system}
\begin{figure}[!htp]
  \centering
\includegraphics[width=1\linewidth]{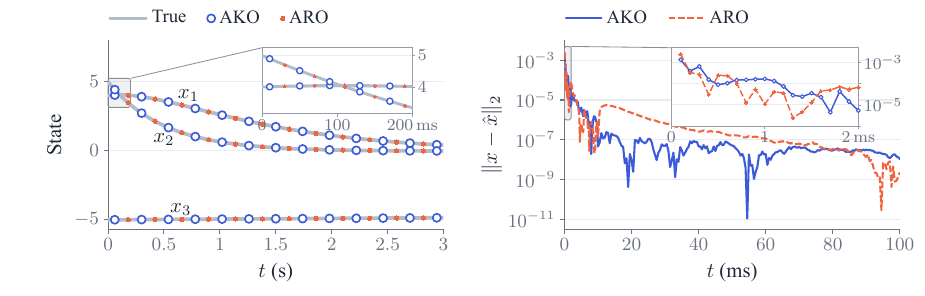}
\caption{State trajectories (left) and numerical reconstruction errors (right).
  }
  \label{fig1}
\end{figure}

Consider the observable LTI system with
\begin{equation}
 A=\begin{bmatrix}
 -1&1&0\\
 0&-2&0.01\\
 0&0&-0.01
 \end{bmatrix},\qquad B=0,\qquad C=\begin{bmatrix}1&0&0\end{bmatrix}.
\end{equation}
We take $x(0)=(4,5,-5)^\top$ and measure $y=x_1$.
For the KAO, we set $\xi(0)=0$ and $a=1$. For the RAO, we use
$k(t)=k_0[1-\lambda_{\min}(P(t))/\varepsilon]_+$ with
$k_0=6>2\lVert A\rVert_2$ and $\varepsilon=10^{-3}$.
Both information matrices vanish at $t=0$. For $t>0$, we solve the
two full-rank linear systems using diagonal scaling and Cholesky
factorization. We first reconstruct the state at $0.1$ ms.
The error norms in Fig.~\ref{fig1} reflect rounding and integration errors near $t=0$.

The observability matrix is ill-conditioned, with
$\kappa_2(\mathcal O)\simeq1286.14$.
We simulate the Luenberger observer
$\dot{\hat x}=A\hat x+L(y-C\hat x)$, $\hat x(0)=0$,
for three pole assignments:
(i) $(-1,-2,-0.05)$ with $L=\col(0.04,0.0396,7.8804)$,
(ii) $(-3,-3,-3)$ with $L=\col(5.99,12.93,2673.09)$,
and (iii) $(-5,-6,-7)$ with $L=\col(14.99,74.84,20893.18)$.

\begin{figure}[!htp]
  \centering
\includegraphics[width=1\linewidth]{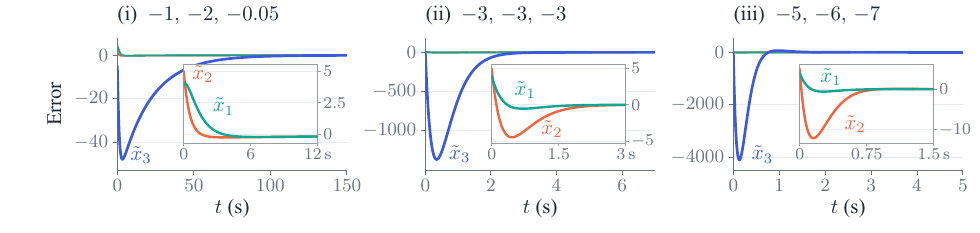}
\caption{Luenberger estimation errors $\tilde x_i=x_i-\hat x_i$
  for the three nominal pole sets.  }
  \label{fig2}
\end{figure}
As the simulation results show, the practical effectiveness of the Luenberger observer is rather limited for the system under consideration due to the fact that its observability matrix is nearly singular. Achieving a satisfactory convergence rate requires large observer gains, which in turn produces large transient peaks reaching hundreds of times of initial error. Clearly, the performance of KAO and RAO exhibit improved performance compared with the classical Luenberger observer.

\subsection{A system with nonlinear output map}
\begin{figure}[!htp]
  \centering
\includegraphics[width=1\linewidth]{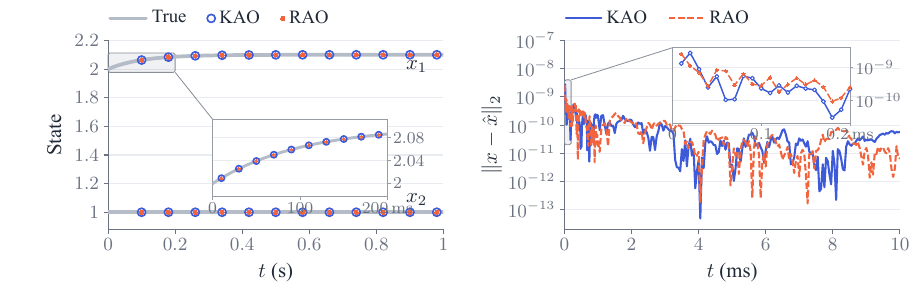}
\caption{Transient of the state vector $x(t)$, state vector estimate $\hat x(t)$ and state estimation error norm $|x(t)-\hat x(t)|$.}
  \label{fig3}
\end{figure}

Consider the two-dimensional system \eqref{sys} with
\begequ
\lab{nonobssys}
A(t) = \begin{bmatrix}
	0 & e^{-kt}\\
	0 & 0
\end{bmatrix}, \quad
\quad B(t)=0,
\quad
h(x) = \begin{bmatrix}
	x_1 +x_1^2 \\
	x_1^2
    \end{bmatrix},
\endequ
and $k>0$.
According to Lemma \ref{lem3} we can rewrite the output function $h(x)$ using known functions $\xi$ and $\Phi$ in the form \eqref{nlpre}. For the considered system we obtain
\begin{equation}
	M = \begin{bmatrix}
		\xi_1 + \xi_1^2 \\
		\xi_1^2
	\end{bmatrix},
	\varphi_{nl}^\top=\begin{bmatrix}
		-(1+2\xi_1)\Phi_{11} &-(1+2\xi_1)\Phi_{12} &\Phi_{11}^2 &2\Phi_{11}\Phi_{12} &\Phi_{12}^2 \\
		-2\xi_1 \Phi_{11} &-2\xi_1 \Phi_{12}  &\Phi_{11}^2 &2\Phi_{11}\Phi_{12} &\Phi_{12}^2
	\end{bmatrix},
\end{equation}
and the mapping $\calg(\theta) = \begin{bmatrix}
	\theta_1 &\theta_2 &\theta_1^2 &\theta_1 \theta_2 &\theta_2^2
\end{bmatrix}^\top$. A left inverse mapping of $\calg$ can be defined as $\calg^{\tt L}(\cdot) = [I_2 \quad \mathbf{0}_{2\times 3}]$.
The simulation results for the KAO and RAO with $k=10$ and $x(0)=\col(2,1)$ are shown in Fig.~\ref{fig3}. We set $a=0.5$  for the KAO and $k_0=6$, $\varepsilon=10^{-3}$ for the RAO. Interestingly, despite the absence of an external input, the
time-varying dynamics provide sufficient excitation for both observers to achieve exact state reconstruction up to numerical precision.

\subsection{Permanent Magnet Synchronous Motor (PMSM)}
In this subsection, we apply the proposed KAO to the problem of sensorless estimation of surface-mounted PMSMs---a topic that has attracted an enormous amount of attention from drives practitioners as well as control theoreticians.

The sensorless estimation problem for PMSM is formulated as follows. Given the electrical dynamics of the PMSM (in the stationary $\alpha\beta$ frame) \cite{NAMbook,ORTetal_tcst10}:
\begin{equation}
    \dot{\lambda} = v-Ri,
    \label{eq:spmsm}
\end{equation}
where $\lambda(t)\in\mathbb R^2$ is the stator flux, $i(t)\in\mathbb R^2$ is the measured stator current, $v(t)\in\mathbb R^2$ is the applied voltage, and $R>0$ is the stator resistance. The flux-current relation is given by
\begin{equation}
    \lambda=Li+\psi_m c(\theta),
    \label{eq:flux_current}
\end{equation}
where $L>0$ is the stator inductance, $\psi_m>0$ is the permanent-magnet flux linkage, $\theta(t) \in \mathbb{S}$ is the rotor angle, and
$
    c(\theta):=\col(\cos\theta,\sin\theta).
$
The {\em objective} is to reconstruct the rotor angle from the measurements of current and voltage, assuming all parameters are {\em known}.

It follows from \eqref{eq:flux_current} that the rotor angle can be recovered from the stator flux and current as
\begin{equation*}
    \theta=\operatorname{atan2}
    \left(\lambda_2-Li_2,\lambda_1-Li_1\right).
    \label{eq:rotor_angle}
\end{equation*}
Therefore, the rotor angle estimation may be formulated in terms of estimation of the flux.

To apply the KAO we need to find a representation of the PMSM dynamics \eqref{eq:spmsm}, \eqref{eq:flux_current} in state-affine form, a result that is presented in the following lemma.

\begin{lemma}
\rm
Consider the SPMSM model \eqref{eq:spmsm}--\eqref{eq:flux_current}. Define the polynomial {\em lifting}
\begin{equation}
    z:=\phi(\lambda)
    =\col(\lambda,|\lambda|^2).
    \label{eq:spmsm_lifting}
\end{equation}
Then, along every trajectory of the SPMSM model \eqref{eq:spmsm}, \eqref{eq:flux_current},
$z$ satisfies the state-affine representation
\begin{equation}
    \begin{aligned}
        \dot z &= A(i,v)z+B(i,v),\\
        y &= C(i)z,
    \end{aligned}
    \label{eq:spmsm_affine}
\end{equation}
with
\[
\begin{aligned}
    A(i,v)
    &:=
    \begin{bmatrix}
        {\bf 0}_{2\times2} & {\bf 0}_{2\times1}\\
        2(v-Ri)^\top & 0
    \end{bmatrix},
    \;
    B(i,v):=
    \begin{bmatrix}v-Ri \\ 0\end{bmatrix},\;
     C(i):=
    \begin{bmatrix}-2Li^\top&1\end{bmatrix}.
\end{aligned}
\]
\end{lemma}

\begin{proof}
Since $|c(\theta)|=1$, the flux-current
relation \eqref{eq:flux_current} implies
\begin{equation*}
    |\lambda-Li|^2=\psi_m^2.
\end{equation*}
Expanding this identity yields
\(
    |\lambda|^2-2Li^\top\lambda
    =\psi_m^2-L^2|i|^2.
\)
Now, we define the measurable alternative output
$
    y:=\psi_m^2-L^2|i|^2,
$
which satisfies
\begin{equation}
    y=|\lambda|^2-2Li^\top\lambda.
    \label{eq:spmsm_output_relation}
\end{equation}

Using \eqref{eq:spmsm} we get
\begequ
\lab{dotlamsqu}
    \frac{d}{dt}|\lambda|^2
    =2\lambda^\top(v-Ri).
\endequ
Combining \eqref{eq:spmsm}, \eqref{eq:spmsm_lifting}, \eqref{eq:spmsm_output_relation} and \eqref{dotlamsqu}
 we get \eqref{eq:spmsm_affine}.
\end{proof}

\begin{figure}[!htp]
\centering
\includegraphics[width=.77\linewidth]{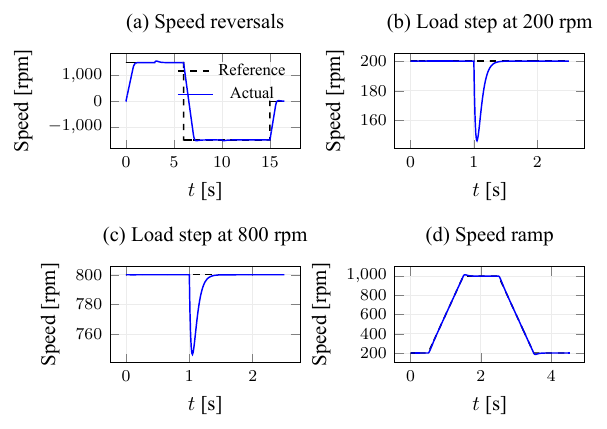}
\caption{PMSM operating modes in \cite{ORTetal_tcst10}.}
\label{fig4}
\end{figure}

\emph{Simulation Results}.
{Using the KAO proposed in Proposition \ref{pro1} to the above lifted affine model for PMSMs, the flux and the rotor angle can be estimated as
\begin{equation*}
\begin{aligned}
    \hat \lambda & = \col(\hat z_1, \hat z_2)
    \\
    \hat\theta &=
\operatorname{atan2}
(\hat\lambda_2-Li_2,\hat\lambda_1-Li_1).
\end{aligned}
\end{equation*}
In the sequel, we evaluate its performance under several standard conditions considered in \cite{ORTetal_tcst10}.

The simulations are performed using the nominal
SPMSM model, with the electrical parameters
reported in Table I of \cite{ORTetal_tcst10}.
For the speed-reversal scenario, we consider
$R=0.065~\Omega$, $L=0.655$ mH, and
$\psi_m=0.146$ Wb, while the remaining scenarios
use $R=0.875~\Omega$, $L=1.14$ mH, and
$\psi_m=0.11$ Wb.
The observer is implemented with a sampling
period of $125~\mu$s and a Kreisselmeier
filter parameter $a=12$.
The algebraic reconstruction is activated when
$\mathrm{rcond}(\Psi) \geq 10^{-6}$.
To isolate the observer performance, the motor
is operated under a conventional field-oriented
controller using the actual rotor position and
speed, whereas the KAO uses only the measured
stator currents and applied voltages.

Four operating conditions are considered:
(i) speed reversals from $1500$ to $-1500$ rpm,
followed by deceleration to standstill;
(ii) constant-speed operation at $200$ rpm
with a $3$ Nm load-torque step;
(iii) the same load disturbance at $800$ rpm;
and (iv) speed variations between $200$ and
$1000$ rpm.
The corresponding speed responses are shown
in Fig.~\ref{fig4}.
In all four operating conditions, $\Psi$
becomes non-singular after a very small time interval. Notice that speed variations, load
disturbances, and instantaneous zero-speed
crossings do not prevent the accumulation
of sufficient information for reconstruction.
Finally, Fig.~\ref{fig6} illustrates the
electrical-angle estimation under
the four operating conditions, respectively.
After the excitation condition is satisfied,
the proposed KAO accurately reconstructs the
rotor position, including during speed reversals,
load-torque disturbances, and speed variations.
}

\begin{figure}[!htp]
\centering
\includegraphics[width=.77\linewidth]{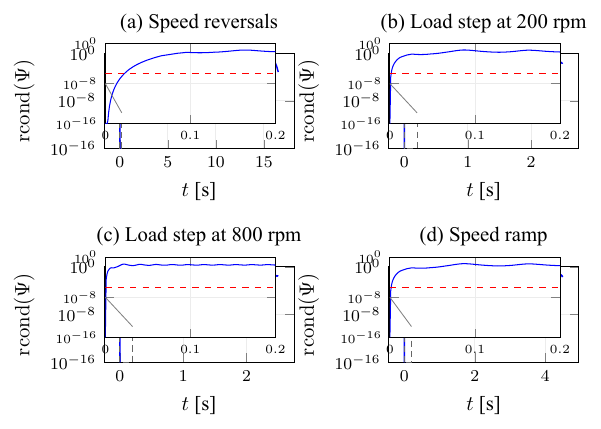}
\caption{Conditioning of the 3D KAO information matrix
for the four moving-rotor cases.
The dashed red line denotes the numerical reconstruction
threshold $\mathrm{rcond}(\Psi)=10^{-6}$.
}
\label{fig5}
\end{figure}
\begin{figure}[!htp]
\centering
\includegraphics[width=.77\linewidth]{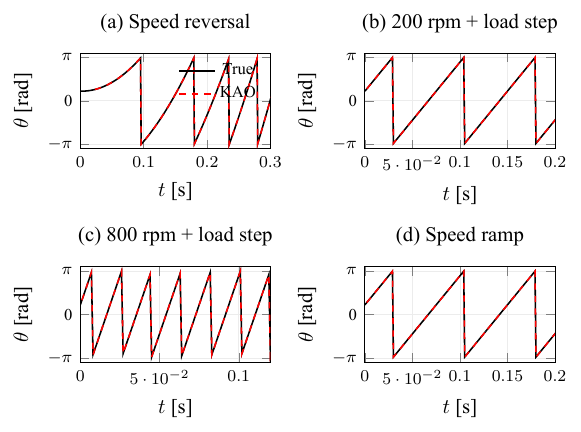}
\caption{Angle estimation by the KAO in all four moving-rotor operating modes.}
\label{fig6}
\end{figure}
\subsection{A self-sensing active magnetic bearing system}
\label{sec:amb}

\begin{figure}[htp]
\centering
\includegraphics[width=.45\linewidth]{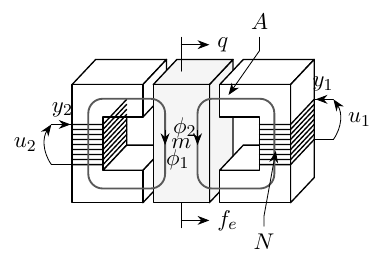}
\caption{Opposed electromagnets: a single-axis AMB supporting a mass $m$.}
\label{fig7}
\end{figure}

In this subsection, we apply the proposed  {RAO} to the single-axis self-sensing active magnetic bearing (AMB) system depicted in Fig.~\ref{fig7} \cite{MASbook}. AMBs
have emerged as a prevalent and promising technology, demonstrating outstanding performance and potential in multiple industrial rotating machines, such as compressors, turbines, and generators. The electrical port variables are the applied voltages $u=\col(u_1,u_2)$ and the measured currents $y=\col(y_1,y_2)$, whereas the mechanical variables are the displacement $q$ and the momentum $p$.

The dynamics of the AMB system are described by
\begin{subequations}\label{stamod}
\begin{align}
\dot\phi_i&=\frac{1}{N}(u_i-Ry_i),\;i \in \{1,2\}\label{stamod1}\\
\dot q&=\frac{p}{m},\label{stamod3}\\
\dot p&=\frac{N}{c_1}(\phi_1^2-\phi_2^2),\label{stamod4}\\
y_1&=\frac{2}{c_1}(c_2-q)\phi_1,\label{stamod5}\\
y_2&=\frac{2}{c_1}(c_2+q)\phi_2.\label{stamod6}
\end{align}
\end{subequations}
Here $\phi_1$ and $\phi_2$ are the magnetic fluxes, $R$ is the winding resistance, $N$ is the number of turns, $m$ is the mass, and $c_1,c_2$ are positive magnetic circuit parameters.\footnote{In \cite{ZARetal} we present an adaptive observer with $c_2$ unknown.}   All parameters are assumed to be known. The objective is to reconstruct $(\phi_1,\phi_2,q,p)$ from $u$ and $y$, without differentiating the measured signals. We consider forward-complete nominal trajectories with bounded fluxes and displacement and locally integrable coefficients.

Similarly to the PMSM example, we first immerse the AMB
dynamics into a state-affine system. To this end, define
$
\phi:=\col(\phi_1,\phi_2),\;
z:=\frac{1}{N}(u-Ry),\;
J:=\diag(1,-1),
$
and
$
\alpha:=\frac{N}{c_1}.
$
Selecting the immersion
\begequ
\lab{extsta}
x:=\col(\phi,q,p,F),\qquad
F:=\alpha\phi^\top J\phi,
\endequ
we obtain a state-affine system with nonlinear, indeed polynomial, output
\begin{equation}
\label{eq:amb:immersion}
\dot x=
\begin{bmatrix}
\mathbf{0}_{2\times2}&0&0&0\\
\mathbf{0}_{1\times2}&0&1/m&0\\
\mathbf{0}_{1\times2}&0&0&1\\
2\alpha z^\top J&0&0&0
\end{bmatrix}x
+\begin{bmatrix}z\\ \mathbf{0}_{3\times1}\end{bmatrix},
\quad
y=\frac{2}{c_1}(c_2I_2-qJ)\phi.
\end{equation}
Clearly, the unforced system associated with
\eqref{eq:amb:immersion} is unstable. Indeed, the solution of the homogeneous system
with initial condition $\col({\bf 0}_{4\times1},1)$ is given by
$\col({\bf 0}_{2\times1},t^2/(2m),t,1)$.
 {Consequently, the stability assumption of Proposition~\ref{pro1} is violated, which motivates
the application of the RAO instead of the KAO.}

We proceed now to apply the RAO.
In view of the particular structure of the output map,
it suffices to consider the reduced lifting
\begin{equation}
\label{eq:amb:lift}
x_{nl}:=\col(x,q\phi,p\phi,F\phi,
             |\phi|^2,\phi_1\phi_2).
\end{equation}
Indeed, defining $S:=\phi\phi^\top$, we have
\[
S=
\frac{1}{2}
\begin{bmatrix}
|\phi|^2+F/\alpha&2\phi_1\phi_2\\
2\phi_1\phi_2&|\phi|^2-F/\alpha
\end{bmatrix}.
\]
Moreover, direct differentiation yields
\begin{align*}
\frac{d}{dt}(q\phi)&=qz+\frac{1}{m}p\phi,\\
\frac{d}{dt}(p\phi)&=pz+F\phi,\\
\frac{d}{dt}(F\phi)&=Fz+2\alpha SJz,\\
\frac{d}{dt}|\phi|^2&=2z^\top\phi,\\
\frac{d}{dt}(\phi_1\phi_2)&=z_1\phi_2+z_2\phi_1.
\end{align*}
Hence, the lifted system takes the form \eqref{lifted}.
Consequently, provided that the pair $(C_{nl},A_{nl}(t))$
is observable on $[0,T]$ and the boundedness conditions
of Proposition~\ref{prop:nl-rao} hold, applying the RAO
\eqref{nlrao} yields
\[
\col(\phi_1,\phi_2,q,p)
=
\begin{bmatrix}{\bf I}_4&{\bf 0}_{4\times9}\end{bmatrix}
P_{nl}^{-1}\zeta_{nl},
\qquad \forall t\geq T.
\]

\emph{Simulation results}.
We illustrate the performance of the RAO in a single-axis AMB commissioning
test. We use the parameters reported in Table~1 of \cite{BONetal_act18}. For a bias current $I_b=1.4$ A,
let $\phi_b=L_0 I_b/N$. We prescribe the displacement and common flux
\(
 q(t)=[32\cos(24\pi t)+6\cos(62\pi t)]\,\mu{\rm m},\;
 \phi_c(t)=\phi_b[1+0.12\sin(38\pi t)].
\)
Setting $\phi_{1,2}=\phi_c\pm m\ddot q/(4\alpha\phi_c)$, with $\alpha=N/c_1$,
satisfies the mechanical equation identically. We generate the voltages $u_i=Ry_i+N\dot\phi_i$ analytically. We initialize $P_{nl}$ and $\zeta_{nl}$ at zero and set $k_0=3.2$ and
$\varepsilon=10^{-5}$ in normalized coordinates.
To assess the effect of measurement noise, we add independent zero-mean
Gaussian samples of standard deviation $\sigma$ to each current channel
at 10 kHz and interpolate the noise linearly between samples. We use the
same corrupted currents in the output equation and in $z_i=(u_i-Ry_i^{\rm meas})/N$.
\begin{figure}[!htp]
\centering
\includegraphics[width=1\linewidth]{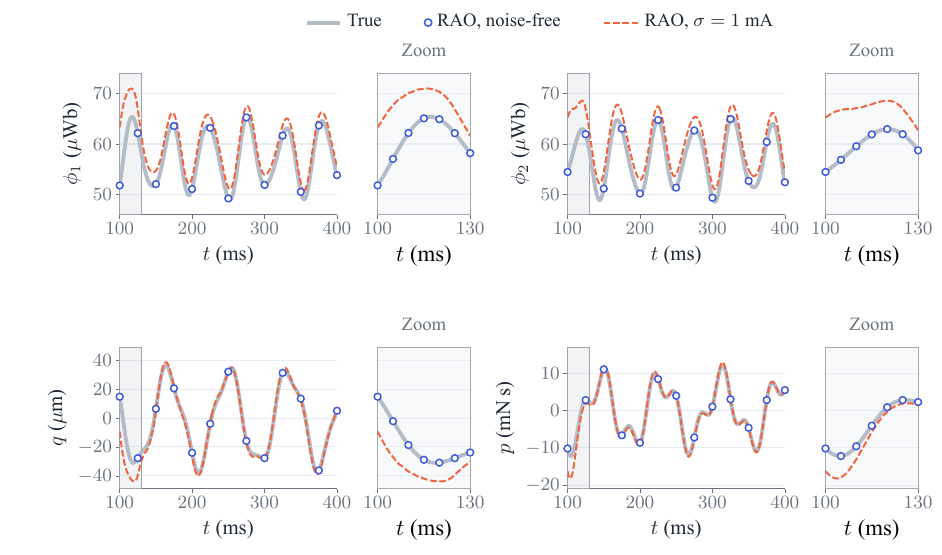}
\caption{AMB states and RAO estimates for noise-free and noisy measurements }
\label{fig:amb:states}
\end{figure}

\section{Concluding Remarks}
\lab{sec6}
We have presented two new observers for state-affine systems which enjoy the following features: (i) Far superior transient performance; (ii) structural simplicity; (iii) Applicability to {\em non-UCO systems}, or systems with trajectories converging to unobservable states; (iv) As discussed in \cite{ORTetal_aut26} the design can be extended to systems with unknown time-varying or switching parameters as well as output measurement with time-varying delay.

We have presented two physical examples whose mathematical model is not in state-affine form. However, with the inclusion of a suitable system immersion we have transformed it in the required form. This procedure has been done on  case-by-case basis and no systematic procedure to solve the required PDE has been developed, see {\em e.g.}, \cite{ORTetal_ajc26} . Current research is under way to answer this important question.

\section*{Acknowledgments}
This paper is supported by the Ministry of Science and Higher Education of the Russian Federation (project No. FSER-2025-0002).  {B. Yi was supported by the Natural Sciences and Engineering Research Council of Canada (NSERC) under Grant RGPIN-2024-04786, and the Fonds de recherche du Québec (FRQ).}
Some simulations and theoretical derivations were carried out using the AI tools Gemini {and ChatGPT Plus}.  {All derivations and numerical results were independently verified by the authors, who take full responsibility for the content of this article.}

\clearpage
\appendix
\section{On Interval Excitation}
\lab{appa}
The first three points of the following result were reported in \cite[Lemma 3]{WANORTBOB}, while the fourth one may be found in \cite[Lemma 1]{KUBetal}.

\begin{theorem}
\lab{the1}
Consider the following LRE
\begequ
\lab{LRE}
y(t)=\phi^\top(t)\theta,
\endequ
where $y(t)\in\rea$, $\theta\in\rea^q$,  {and $\phi(t)\in\rea^q$ is continuous. Given $t_0\geq0$ and $t_c>0$, define $\cali:=[t_0,t_0+t_c]$. The following statements are equivalent.}

\begenu
\item[{\bf S1}] The LRE \eqref{LRE} is {\em identifiable}  {on $\cali$}, {\em i.e.}, $\exists\;\{t_i\}_{i\in \bar q} \in \cali$ such that
$$
\rank\Big\{\begmat{\phi(t_1)|\phi(t_2)|&\cdots&|\phi(t_q)}\Big\}=q.
$$
\item[{\bf S2}] $\phi(t)$ is {\em interval exciting}, {\em i.e.},
$\exists\;t_0 \geq 0,\;t_c >0,\;C_c >0$ such that
$$
\int_{t_0}^{t_0+t_c} \phi(s) \phi^\top(s)\, ds \geq C_c I_q
\;\iff\;
 {\int_{t_0}^{t_0+t_c} \big[\phi^\top(s) v\big]^2 ds \geq C_c,\;
\forall v \in \mathbb{R}^q,\; |v|=1.}
$$

\item[{\bf S3}] {For the representation $\phi^\top(t)=C(t)\Phi(t,0)$, as in Lemma~\ref{lem1},
where $\Phi(\cdot,\cdot)$ is the state transition matrix
of the homogeneous system $\dot x=A(t)x$,}
the pair $(C(t),A(t))$ is {\em observable} on $\cali$,
{\em i.e.}, the observability Gramian satisfies
$$
W(t_0,t_0+t_c):=
\int_{t_0}^{t_0+t_c}
\Phi^\top(\tau,t_0)C^\top(\tau)C(\tau)
\Phi(\tau,t_0)d\tau\succ0.
$$
Equivalently,  {the {\em unobservable subspace}
$
\bar{\mathcal O}:=
\{x_0\in\rea^q\;|\;C(t)\Phi(t,t_0)x_0=0,\;
\forall t\in\cali\}
$
is trivial, that is, $\bar{\mathcal O}=\{0\}$.}

\item[{\bf S4}] The scalar functions $\phi_i(t)\in\rea$, $i\in\bar q$, are
{\em linearly independent} on the interval $\cali$. That is,  {for any
constants $a_i\in\rea$, $i\in\bar q$}, the following implication is true
$$
\sum_{i=1}^q a_i\phi_i(t)=0,\;\forall t\in\cali
\quad \implies \quad a_i=0,\; {\forall}\,i\in\bar q.
$$
\endenu
\end{theorem}


\begin{thebibliography}{00}
\bibitem{BERbook}
P. Bernard, {\em Observer Design for Nonlinear Systems}, Springer,  vol. 479, 2019.

\bibitem{KALBUC}
R. Kalman and R. Bucy,  New results in linear filtering and prediction theory, {\it J. Basic Eng}. vol. 83, no. 1, pp. 95--108, 1961.

\bibitem{BESbook}
G. Besancon (ed.), {\em Nonlinear Observers and Applications}, Springer, LNCIS, vol 363, 2007.

\bibitem{WANORTBOB}
L. Wang, R. Ortega and A. Bobtsov,  Observability is sufficient for the design of globally exponentially convergent state observers for state-affine nonlinear systems, \AUT, vol. 149,  110838, 2023.

\bibitem{ORTetal_aut21_gpebo}
R. Ortega, A. Bobtsov, N. Nikolayev, J. Schiffer and D. Dochain, Generalized parameter estimation-based observers: application to power systems and chemical-biological reactors,  \AUT,  vol. 129, 109635, 2021.

\bibitem{BEZetal}
V. Bezzubov, A. Bobtsov, D. Efimov, R. Ortega and N. Nikolayev, Adaptive state observation of linear time-varying systems with delayed measurement and unknown parameters, \IJRNLC, vol. 33, pp. 1203-1213, 2022.

\bibitem{BOBetalaut21}
A. Bobtsov, N. Nikolaev, R. Ortega and D. Efimov, State observation of LTV systems with delayed measurements: A parameter estimation-based approach with fixed convergence time, \AUT, Vol. 131, pp. 109674, 2021.

\bibitem{BOBetalijc}
A. Bobtsov, R. Ortega, B. Yi and N. Nikolayev, Adaptive state estimation of state-affine systems with unknown time-varying parameters, \IJC, vol. 95, no. 9, pp. 2460-2472, 2021.

\bibitem{YIMAN}
B. Yi, L. Wang, and I.R. Manchester, Attitude estimation from vector measurements: Necessary and sufficient conditions and convergent observer design, \TAC, vol. 69, no. 1, pp. 511-518, 2023.

\bibitem{YIJINMAN}
B. Yi, C. Jin and I. R. Manchester, Globally convergent
visual-feature range estimation with biased inertial
measurements, \AUT, vol. 146, 110639, 2022.

\bibitem{ORTetal_aut26}
R. Ortega, A. Bobtsov, A.  Pyrkin and O. Zarina, An algebraic observer for state-afine systems, {\tt arXiv:2609.24339}, \AUT, (submitted), 2026.

\bibitem{ORTNIKGER}
R. Ortega, V. Nikiforov and D. Gerasimov, On modified parameter estimators for identification and adaptive control: a unified framework and some new schemes, \ARC, vol. 50, pp. 278-293, 2020.

\bibitem{ORTetal_tac21}
R. Ortega, S. Aranovskiy, A. Pyrkin, A Astolfi and A. Bobtsov, New results on parameter estimation via dynamic regressor extension and mixing: Continuous and discrete-time cases, \TAC, vol. 66, no. 5, pp. 2265-2272, 2021.

\bibitem{KRE}
G. Kreisselmeier, Adaptive observers with exponential rate of convergence, \TAC, vol. 22, pp. 2-8, 1977.

\bibitem{ARAetal_tac23}
S. Aranovskiy, R. Ushirobira, M. Korotina and A. Vedyakov, On preserving-excitation properties of Kreisselmeiers regressor extension scheme, \TAC, vol.  68, no.2, pp. 1296-1302, 2022.

\bibitem{KRERIE}
G. Kreisselmeier and G. Rietze-Augst, Richness and excitation on an interval---with application to continuous-time adaptive control, \TAC, vol. 35, no. 2, pp. 165-171, 1990.

\bibitem{TAObook}
G. Tao, {\em Adaptive Control Design and Analysis}, vol. 37,  John Wiley \& Sons, New Jersey, 2003.

\bibitem{RUGbook}
W.J. Rugh, {\em Linear Systems Theory}, 2nd Edition, Prentice hall, NJ, 1996.


\bibitem{ARAetal_tac17}
S. Aranovskiy, A. Bobtsov, R. Ortega and A. Pyrkin, Performance enhancement of parameter estimators via dynamic regressor extension and mixing,  {{\em IEEE Transactions Automatic Control}},  Vol. 62, No. 7, pp. 3546-3550, 2017.

\bibitem{KWOetal}
 {W. H. Kwon, P. S. Kim and P. Park, A receding horizon Kalman FIR filter for
linear continuous-time systems, {\em IEEE Trans. Automatic Control}, vol. 44,
no. 11, pp. 2115-2120, 1999.}

\bibitem{Anderson1979}
 {B. D. O. Anderson and J. B. Moore, \emph{Optimal Filtering}, Prentice-Hall, Englewood Cliffs, NJ, 1979.}

\bibitem{EFIetal}
D. Efimov, R. Ushirobira, R. Ortega and J. Wang, Design of adaptive observers for nonlinearly parameterized systems via embedding to descriptor dynamics, {\em 23rd IFAC World Congress}, Busan, Republic of Korea, August 23-28, 2026.

\bibitem{YIFANORT}
B. Yi, L. Fang, and R. Ortega, On transformability conditions for parameter estimation-based observers in nonlinear systems, {\em 65th IEEE Conference on Decision and Control}, (CDC26), Honolulu, Hawaii, December 15-18, 2026.

\bibitem{ORTetal_aut24}
R. Ortega, A. Bobtsov,  N. Nikolayev and R. Costa, Parameter estimation of two classes of nonlinear systems with non-separable nonlinear parameterizations, \AUT, 163, 111559, 2024.

\bibitem{NAMbook}
K. Nam, {\em AC Motor Control and Electric Vehicle Applications}, CRC Press, 2017.

\bibitem{MASbook}
E. H. Maslen,  Self-sensing magnetic bearings, in G. Schweitzer and E.H. Maslen (Eds.), {\em Magnetic Bearings: Theory, Design, and Application to Rotating Machinery}, Springer, Berlin/Heidelberg, Chapter 15, pp. 435-459.

\bibitem{ORTetal_tcst10}
R. Ortega, L. Praly, A. Astolfi, J. Lee and K. Nam, Estimation of rotor position and speed of permanent magnet synchronous motors with guaranteed stability, \CST, vol. 19, pp. 601--614, 2010.

\bibitem{ZARetal}
O. Zarina, A. Bobtsov, R. Ortega and N. Martyukhova, An algebraic state observer for a self-sensing active magnetic bearing system with unknown air gap length,  {\em J. of Dynamic Systems, Measurement, and Control}, (submitted), {\tt arxiv:2606.10157}, 2026.

\bibitem{BONetal_act18}
A. Bonfitto, L. M. Castellanos Molina, A. Tonoli and N. Amati,
Offset-free model predictive control for active magnetic bearing systems, {\em Actuators}, vol. 7, no. 3, Art. no. 46, 2018.

\bibitem{ORTetal_ajc26}
R. Ortega, A. Bobtsov, J. G. Romero and L. Fang: Immersion of a class of nonlinear systems into state-affine ones for design of generalized parameter estimation-based observers: a simple algebraic procedure, \AJC,  ASJC70137, 2026.

\bibitem{KUBetal}
A. B. Kubik, A. Rapaport, B. Ivorra and A. M. Ramos, About identifiability and observability for a class of dynamical systems, {\tt (arXiv:2408.11482)}, 2024.

\bibitem{SASBODbook}
S. Sastry and M. Bodson, {\em Adaptive Control: Stability, Convergence and Robustness}, Prentice-Hall, New Jersey, 1989.
\end{thebibliography}
\end{document}